\documentclass[aip,aml,amsmath,amssymb,reprint,floatfix]{revtex4-2}

\usepackage{graphicx}
\usepackage{xcolor}
\usepackage{url}
\usepackage{amsmath,amsthm}
\usepackage{hyperref}
\usepackage{cleveref}
\begin{document}

\title{Single-Pass Neural Inversion of a Weak Difference Signal for Chip-Scale Spectropolarimetry}

\author{Wenxi Cai}
\author{Juhyeon Kim}
\author{Ruixing Jin}
\author{Xiyuan Li}
\author{Qing Qu}
\author{Pei-Cheng Ku}
\email{peicheng@umich.edu}
\affiliation{Department of Electrical Engineering and Computer Science,
University of Michigan, Ann Arbor, Michigan 48109, USA}

\date{19 October 2026}

\begin{abstract}
 Chip--scale spectral–polarization sensors based on nanostructural encoders shift the burden of resolving spectrum and polarization from bulk optics to computational reconstruction, but their optimization-based decoders are computationally expensive and sensitive to noise. We address the reconstruction of a partially polarized spectrum, characterized by its spectral power \(S_0(\lambda)\) and normalized Stokes parameter \(S_1'(\lambda)=S_1/S_0\), from a polarization-sensitive encoder comprising two orthogonal arrays of elliptical GaN nanopillar photodiodes that output signal arrays \(I_x\) and \(I_y\). The conventional decoder solves this inverse problem sequentially in two least-squares stages with an L2 difference penalty (LS+L2), first estimating \(S_0\) and then recovering \(S_1'\). This iterative approach is computationally intensive, and errors from the first stage propagate into the polarization estimate. We introduce \emph{PolarLiteNet}, a lightweight \(1.05\)-million-parameter neural decoder that reconstructs \(S_0\) and \(S_1'\) \emph{jointly} in a single forward pass. Built on a residual one-dimensional architecture, it is trained exclusively on device-informed simulated spectra featuring randomized peak parameters and wavelength-dependent polarization angles. PolarLiteNet matches the accuracy of LS+L2 in noise-free conditions and outperforms the baseline under modest noise: at a realistic \(1\%\) noise level, it reduces the median reconstruction error by approximately \(45\times\) for \(S_0\) and \(200\times\) for \(S_1'\) (parity \(R^2=0.996\) versus \(0.709\)), while cutting per-spectrum runtime by \(80\times\) to \(0.12\)~ms. By eliminating the noise sensitivity and computational bottleneck of two-stage optimization, single-pass neural decoding with a learned spectral prior enables real-time, on-chip spectral–polarization sensing.
\end{abstract}


\maketitle

\section{Introduction}
\label{sec:introduction}
Miniaturized reconstructive spectrometers encode incident light using compact broadband structures and recover the spectrum computationally, trading optical hardware complexity for algorithmic reconstruction~\cite{guan_review_mcs_2023,zhang_reconstructive_2025}. Examples include disordered photonic structures and colloidal quantum-dot filters~\cite{redding_disordered_2013,bao_quantum_dot_2015}. Other designs use compositionally graded nanowires~\cite{yang_nanowire_2019} or photonic-crystal structures coupled to detector arrays~\cite{wang_photonic_crystal_2019} to produce wavelength-dependent detector responses. Spectrum reconstruction methods typically use iterative optimization or neural inference~\cite{xue_advances_mcs_2024,gao_computational_2022,huang_spectral_imaging_dl_2022}. Optimization-based approaches solve the inverse problem at runtime using a pre-calibrated encoder response, typically formulating it as a regularized least-squares (LS) program with non-negativity constraints and smoothness penalties on the spectral differences, such as total variation or their squared (L2) norm~\cite{sarwar_chip_spectrometer_2022,yao_programmable_2023,yao_benchmarking_2024}. Although accurate, these methods require careful selection of regularization parameters and demand that each new measurement be reconstructed by running an iterative convex optimization algorithm to convergence. Inference-based approaches instead train a neural network offline to reconstruct each measurement in a single forward pass. This strategy shifts computational costs to the training phase, enables rapid inference, and allows the network to learn priors for application-specific spectra directly from the training data, a learned prior that can outperform hand-crafted regularizers in ill-posed inverse problems~\cite{jin_cnn_inverse_2017}. However, reconstruction accuracy depends on how well the training distribution matches the deployed device and its measurement conditions.

\begin{figure*}[t]
    \centering
    \includegraphics[width=\textwidth]{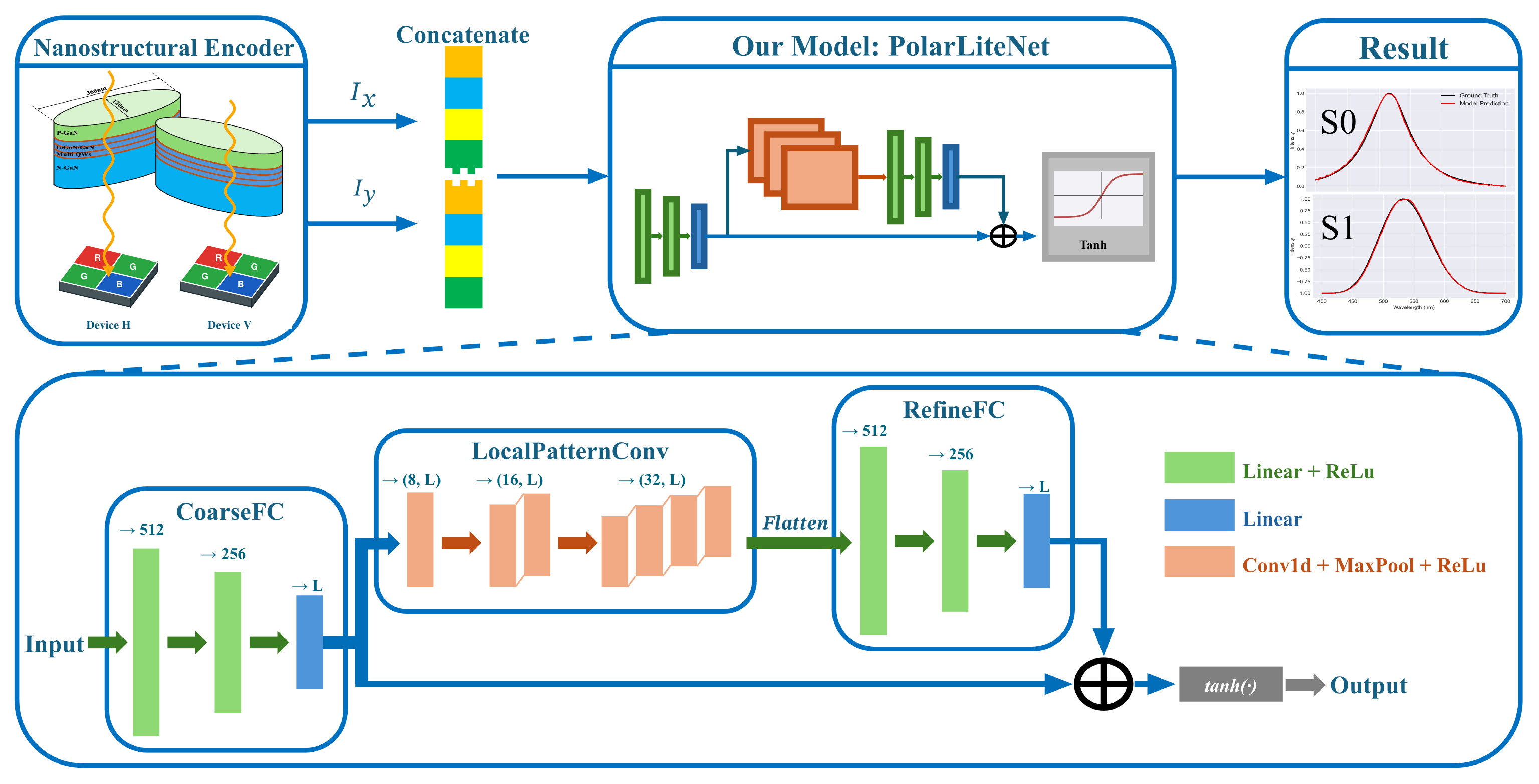}
    \caption{Pipeline of the proposed method. At upper left, the nanostructural encoder and its responsivity are shown. We concatenate the measured signals \(I_x\) and \(I_y\) and feed them to the network. The central block shows the main processing path, which is expanded below. At right, the predicted spectra are compared with the reference data.}
    \label{fig:pipeline}
\end{figure*}

Inference-based spectral reconstruction is well established for intensity-only spectra. Neural decoders have been paired with single-shot spectrometers based on multilayer thin films~\cite{wen_film_spectrometer_2023,bhatti_single_shot_2025} and with plasmonic encoders for feed-forward spectral reconstruction~\cite{brown_plasmonic_neural_2021}. Residual convolutional networks recover spectra from compressed measurements~\cite{kim_rescnn_2020}, and hybrid approaches combine solver-derived spectral features with neural reconstruction~\cite{zhang_solver_informed_2020}. To address the high cost of acquiring large labeled experimental datasets, Chen \textit{et al.}~\cite{chen_sim2real_2024} trained a lightweight residual network exclusively on device-informed simulations derived from the measured responsivity matrix~\cite{li_cleo_synthetic_2023}, achieving performance comparable to optimization baselines at a fraction of the inference cost.

Incorporating polarization information, however, complicates the reconstruction task. Compact spectropolarimeters use plasmonic metasurfaces to spatially separate spectral and polarization components~\cite{chen_plasmonic_spectropolarimetry_2016,ding_gap_plasmon_2017} or tunable liquid-crystal metasurfaces with nonlinear least-squares reconstruction~\cite{ni_spectropolarimetry_2022}. Neural networks have also been used for spectral and polarization analysis on plasmonic rainbow chips~\cite{tua_rainbow_2023}. Although metasurface- and fiber-based spectropolarimeters have demonstrated broadband, full-Stokes reconstruction using deep-learning decoders~\cite{xian_full_stokes_2023,qiu_integrated_spectropolarimeter_2025}, they rely on dedicated polarization-selective optics. Encoding metasurfaces paired with neural decoders have likewise enabled real-time hyperspectro-polarimetric imaging~\cite{zhang_hyperspectro_polarimetric_2024}, and disordered metasurfaces have been used to recover the full Stokes vector from weak dichroism~\cite{fan_weak_dichroism_2023}, although in both cases, the encoder is separate from the detector. Filterless on-chip polarimeters that build polarization sensitivity into the photodetector itself have also been reported~\cite{dai_photothermoelectric_stokes_2022,deng_onchip_polarimeter_2024}, but they target polarization alone rather than the joint spectral--polarization problem. The chip-scale visible-wavelength platform of Kim \textit{et al.}~\cite{kim_spectral_polarization_2025} instead employs GaN elliptical nanopillar photodiodes that function simultaneously as encoders and detectors, with polarization sensitivity arising from strain-induced anisotropy in the absorption of GaN~\cite{ghosh_strained_gan_2002}. Their LS+L2 decoder operates sequentially: an initial non-negative least-squares step with an L2 difference penalty recovers \(S_0(\lambda)\), followed by a second least-squares step that estimates \(S_1'(\lambda)=S_1/S_0\) using the intermediate result \(\hat{S}_0\). Beyond the computational overhead of iterative solvers, this sequential architecture propagates errors from the first stage into the subsequent, inherently noise-sensitive polarization estimation.

To our knowledge, no prior work has applied neural decoding to this class of encoder, whose polarization sensitivity stems from a small responsivity contrast rather than dedicated polarization-selective optics. This regime is precisely where two-stage decoders are most vulnerable: polarization information resides in the weaker difference signal and must be recovered after \(S_0\) using an \(S_0\) estimate that already contains error. We therefore introduce \emph{PolarLiteNet}, a lightweight \(1.05\)-million-parameter network that jointly reconstructs \(S_0\) and \(S_1'\) in a single forward pass, thereby eliminating the error propagation inherent in the two-stage baseline (\Cref{fig:pipeline}). Trained exclusively on device-informed simulated data, PolarLiteNet achieves accuracy comparable to LS+L2 in the noise-free limit. At a realistic \(1\%\) noise level, it reduces the median reconstruction error by approximately \(45\times\) for \(S_0\) and \(200\times\) for \(S_1'\), while decreasing per-spectrum runtime by about \(80\times\). This performance advantage under noise arises from the regularization strategy: the L2 difference penalty relies on a generic, hand-crafted smoothness prior, whereas training on device-informed spectra allows the network to learn the structure of physically plausible spectra. The ablation studies isolate the contributions of the joint output head, residual connection, and convolutional block and evaluate the effects of different training-time noise configurations under matched simulation conditions.

\section{Methods}
\label{sec:methods}

\begin{figure*}[!t]
    \centering
    \includegraphics[width=\textwidth]{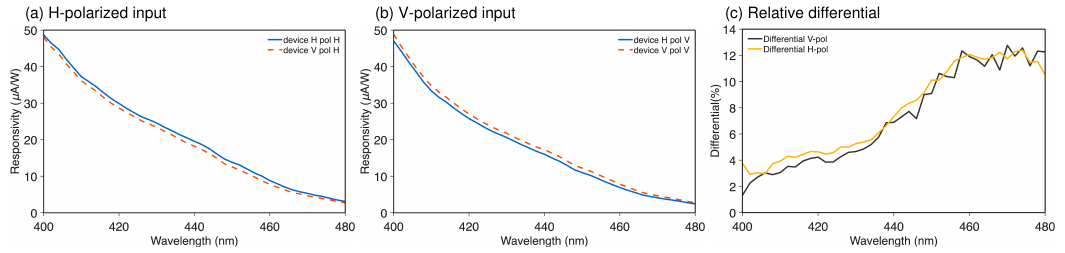}
    \caption{Representative measured responsivities of a nominally identical pair of elliptical-pillar devices oriented along the horizontal (H) and vertical (V) axes. \textbf{(a)}~Under H-polarized illumination, the H-oriented device gives the parallel response \(R_{\parallel}\) and the V-oriented device the perpendicular response \(R_{\perp}\). \textbf{(b)}~Under V-polarized illumination, the roles of the two devices swap. \textbf{(c)}~The relative responsivity contrast \((R_{\parallel}-R_{\perp})/R_{\parallel}\) is calculated independently from the H- and V-polarized measurements. The two estimates follow the same wavelength-dependent trend and span approximately \(1\)--\(13\%\) over \(400\)--\(480\)~nm.}
    \label{fig:device_response}
\end{figure*}

\subsection{Problem Formulation}
We reconstruct a partially polarized signal characterized by its spectral power \(S_0(\lambda)\) and normalized Stokes parameter \(S_1'(\lambda)=S_1(\lambda)/S_0(\lambda)\in[-1,1]\) using a chip-scale encoder comprising two orthogonal arrays of elliptical GaN nanopillar photodiodes~\cite{kim_spectral_polarization_2025}. Each pillar functions as a polarization-sensitive spectral sensor. Its polarization sensitivity comes from strain-induced symmetry breaking in the elliptical pillar: absorption increases when the incident field is polarized along the major axis, so the two arrays exhibit a small deterministic difference in responsivity~\cite{kim_spectral_polarization_2025}. After discretizing the wavelength grid \(\{\lambda_k\}_{k=1}^{K}\) and stacking the calibrated responsivities of \(N\) devices per array into \(R_{\parallel},R_{\perp}\in\mathbb{R}^{N\times K}\), we express the measured signals \(I_x,I_y\in\mathbb{R}^{N}\) as follows, where \(\circ\) denotes the Hadamard product.
\begin{equation}
I_x=\tfrac{1}{2}\!\left[R_{\parallel}\big((1{+}S_1')\circ S_0\big)+R_{\perp}\big((1{-}S_1')\circ S_0\big)\right],
\label{eq:Ix_stack}
\end{equation}
\begin{equation}
I_y=\tfrac{1}{2}\!\left[R_{\parallel}\big((1{-}S_1')\circ S_0\big)+R_{\perp}\big((1{+}S_1')\circ S_0\big)\right].
\label{eq:Iy_stack}
\end{equation}
The objective is to recover \(S_0\) and \(S_1'\) from \(I_x\) and \(I_y\). The structure of Eqs.~\eqref{eq:Ix_stack}--\eqref{eq:Iy_stack} highlights this challenge: the sum \(I_x+I_y=(R_{\parallel}+R_{\perp})S_0\) constrains only \(S_0\), whereas the difference \(I_x-I_y=(R_{\parallel}-R_{\perp})(S_1'\circ S_0)\) carries all polarization information but is attenuated by the small responsivity contrast \(R_{\parallel}-R_{\perp}\) of the elliptical pillars. Recovering \(S_1'\) therefore requires inverting a weak difference signal \(I_x-I_y\) that is bilinear in the unknowns. This inversion is inherently sensitive to noise, and the sensitivity worsens when an inaccurate \(\hat{S}_0\) is used in the second stage of a sequential solver.

\Cref{fig:device_response} shows the representative calibrated responsivities of a nominally identical pair of elliptical-pillar devices, oriented with their major axes along H and V, respectively. Under H-polarized illumination, the H-oriented device yields the parallel response \(R_{\parallel}\) and the V-oriented device yields the perpendicular response \(R_{\perp}\) (\Cref{fig:device_response}(a)). Under V-polarized illumination, these roles reverse, providing an independent estimate of the same two responses (\Cref{fig:device_response}(b)). The relative responsivity contrasts \((R_{\parallel}-R_{\perp})/R_{\parallel}\) derived from both configurations follow a consistent trend and range from approximately \(1\) to \(13\%\) across the \(400\)--\(480\)~nm spectral window (\Cref{fig:device_response}(c)). This agreement between two distinct devices supports both the device-intrinsic origin of the polarization contrast and its reproducibility~\cite{kim_spectral_polarization_2025}.

The depicted devices represent the short-wavelength end of the encoder. Across the array, nanopillars with varying lateral dimensions exhibit distinct spectral responsivities, enabling the ensemble to cover the full \(400\)--\(700\)~nm band (encoder inset in \Cref{fig:pipeline}).

This observation clarifies the preceding analysis: all polarization information must be extracted from the weak difference signal. We employ responsivity matrices \(R_{\parallel}\) and \(R_{\perp}\), obtained during a single calibration step for both the data generator and the LS+L2 baseline, ensuring that all methods are evaluated using identical measured device responsivities.

\subsection{Device-Informed Data Generation}
\begin{figure*}[!t]
    \centering
    \includegraphics[width=\linewidth]{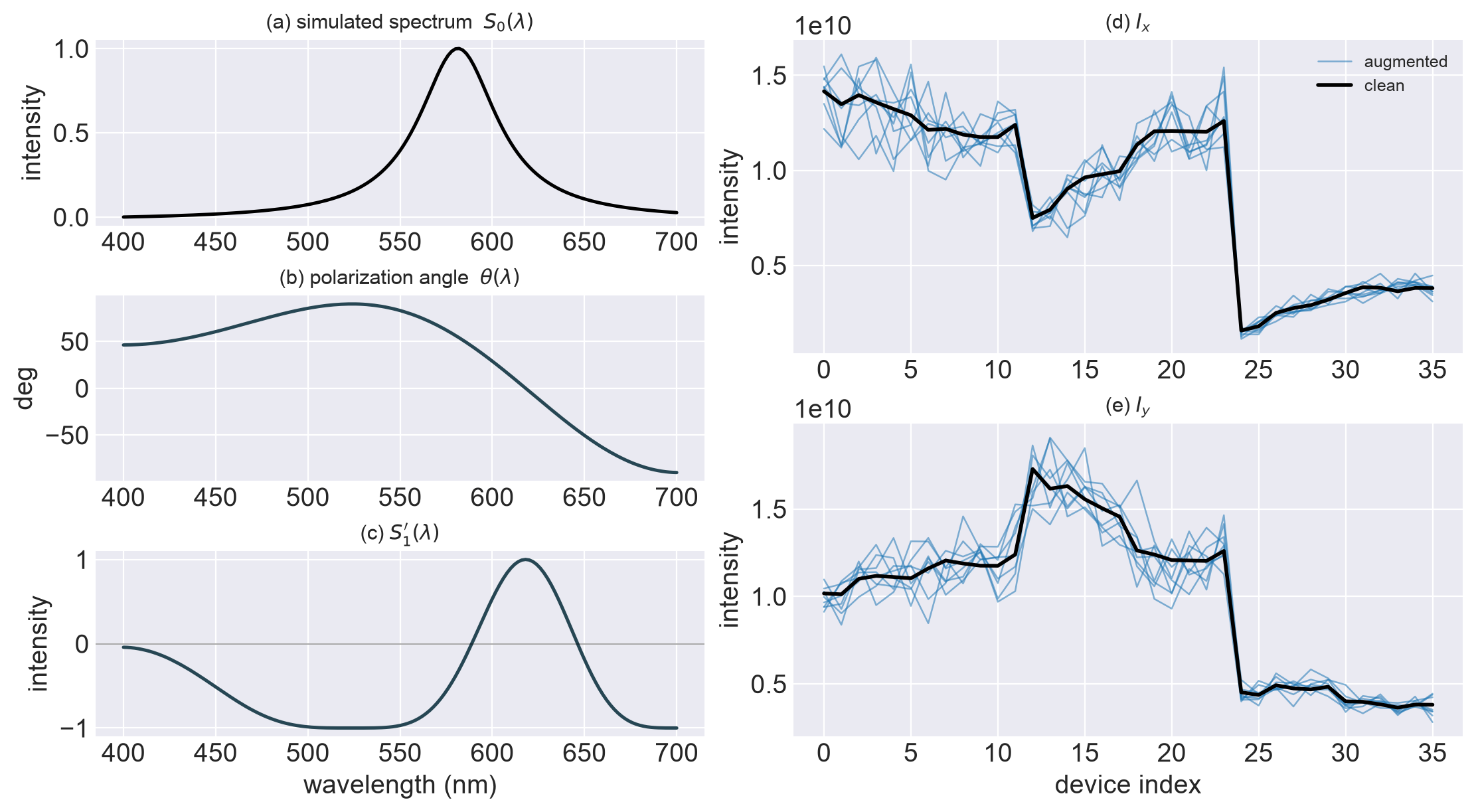}
    \caption{Device-informed data generation. \textbf{Left:} A simulated spectrum \(S_0(\lambda)\) (a), its wavelength-dependent polarization angle \(\theta(\lambda)\) (b), and the resulting normalized Stokes parameter \(S_1'(\lambda)\) (c). \textbf{Right:} The clean detector readouts \(I_x\) (d) and \(I_y\) (e) (black) together with eight realizations under \(10\%\) response and measurement perturbation (blue), illustrating the two noise sources.}
    \label{fig:datagen}
\end{figure*}

Because acquiring large labeled experimental datasets for chip-scale encoders is costly, we adopt the device-informed simulation strategy of reconstructive spectroscopy~\cite{chen_sim2real_2024,li_cleo_synthetic_2023} and generate paired data directly from measured responsivity matrices. Each spectrum \(S_0\) follows a Lorentzian profile sampled on a \(400\)--\(700\)~nm grid with \(2\)~nm spacing. We sample the peak wavelength uniformly from \([450,650]\)~nm and the half-width at half maximum uniformly from \([20,50]\)~nm, corresponding to a full width at half maximum of \([40,100]\)~nm. We generate a wavelength-dependent polarization angle \(\theta(\lambda)\) by drawing independent and identically distributed (i.i.d.) angles in \([-\pi/2,\pi/2]\) and smoothing them with a Gaussian filter to obtain slowly varying profiles, so that \(S_1'=\cos 2\theta\) and the parallel and perpendicular components \(S_0\cos^2\theta\), \(S_0\sin^2\theta\) are encoded via Eqs.~\eqref{eq:Ix_stack}--\eqref{eq:Iy_stack} (\Cref{fig:datagen}, left).

To characterize robustness, we model two independent noise sources at a controllable scale. For each \(R\in\{R_{\parallel},R_{\perp}\}\), we apply a multiplicative response-matrix perturbation \(R_{nk}\to(1+\delta_{nk})R_{nk}\), where \(\delta_{nk}\) is drawn independently for each device \(n\) and wavelength \(k\) to model device-to-device fabrication and calibration mismatch. For each \(I\in\{I_x,I_y\}\), we apply a multiplicative measurement-noise perturbation \(I_n\to(1+\varepsilon_n)I_n\), where \(\varepsilon_n\) is drawn independently for each device \(n\) to model measurement noise. Here, \(\delta_{nk}\) and \(\varepsilon_n\) are zero-mean Gaussian random variables (\Cref{fig:datagen}, right). Unless otherwise specified, each reported noise level corresponds to the standard deviation of its respective perturbation. A single generator provides inputs for both the optimization baseline and the network, ensuring a controlled comparison.

\vspace{-0.4in}

\subsection{Network Architecture: PolarLiteNet}
We normalize the two input arrays jointly using log min-max normalization. For \(y=[I_x,I_y]\), we take \(z=\log(y)\) and \(\hat{y}=[\hat{I}_x,\hat{I}_y]=[z-\min(z)]/[\max(z)-\min(z)]\), placing samples on a common range and suppressing large within-sample differences.
Normalizing \(I_x\) and \(I_y\) jointly preserves their log-intensity differences up to a common scale factor. Because both arrays share the same offset and scale, \(\hat{I}_x-\hat{I}_y\) equals \(\log(I_x/I_y)/[\max(z)-\min(z)]\). Only a scale factor common to all devices is introduced.
 We concatenate \(\hat{I}_x\) and \(\hat{I}_y\) to form the network input.

PolarLiteNet jointly reconstructs \(S_0\) and \(S_1'\) in a single forward pass (\Cref{fig:pipeline}), building on the residual reconstructive-spectroscopy backbone~\cite{chen_sim2real_2024}. A first fully connected block maps the input to a coarse joint estimate. A one-dimensional convolutional block with three stages, each containing a convolution layer, a rectified linear unit (ReLU), and max pooling, extracts local structure along the wavelength axis. A second fully connected block then generates a refinement. We sum this refinement with the coarse estimate via a residual connection to preserve the coarse spectral and polarization structure while capturing fine details. At the output, we pass both the \(S_0\) and \(S_1'\) channels through a hyperbolic tangent function, constraining their predictions to \([-1,1]\). This range directly matches the physical limits of \(S_1'\). For \(S_0\), whose normalized targets lie in \([0,1]\), nonnegativity is learned from the training data rather than being imposed by the activation. Two design choices adapt the scalar backbone to this coupled problem. First, the output layer emits \(S_0\) and \(S_1'\) together as a single length-\(2K\) vector. The shared representation therefore exploits their mutual dependence in Eqs.~\eqref{eq:Ix_stack} and \eqref{eq:Iy_stack}, avoiding the error accumulation of computing \(S_1'\) from a previously estimated \(S_0\). Second, unlike the scalar backbone, which initializes its input layer using the measured responsivity matrix~\cite{chen_sim2real_2024}, PolarLiteNet learns the inverse implicitly from data. Because the forward map is bilinear in \((S_0,S_1')\), a single linear initialization cannot capture it. Training minimizes the mean-squared error over the joint \([S_0,S_1']\) output.

\subsection{Training Setup}
We train PolarLiteNet exclusively on device-informed simulated data based on a one-time responsivity-matrix calibration. We generate data dynamically during training and optimize the model using AdamW with a learning rate of \(10^{-4}\) and a batch size of \(256\), following a cosine-annealed schedule over \(10^{5}\) steps. Unless otherwise noted, we train the primary model on noise-free data and evaluate training-time noise injection in the ablation study presented in \Cref{sec:ablation}. The primary model comprises \(1.05\) million parameters and reconstructs spectra at \(K=151\) wavelength points. Each array contains \(N=36\) devices, so the network input consists of \(72\) entries. Both fully connected blocks employ hidden dimensions of \(512\) and \(256\) with a dropout rate of \(0.25\). The three convolutional stages contain \(8\), \(16\), and \(32\) channels, respectively, with kernel sizes of \(25\), \(11\), and \(5\). Each stage applies max pooling with a window size of \(3\) and a stride of \(2\). We select the checkpoint yielding the lowest error on newly generated validation batches of \(1024\) samples, and each test set likewise comprises \(1024\) samples. All neural models are implemented and trained in PyTorch. We benchmark PolarLiteNet against the LS+L2 baseline on identical hardware.

\section{Results}
\label{sec:results}
We compare PolarLiteNet against the two-stage LS+L2 baseline in terms of reconstruction accuracy under noise, reconstruction fidelity at a fixed operating point, and computational efficiency. The LS+L2 baseline implements the optimization strategy of Kim \textit{et al.}~\cite{kim_spectral_polarization_2025}. It first estimates \(S_0\) via non-negative least squares with an L2 difference penalty, followed by a second least squares stage with the same penalty that estimates \(S_1'\) using \(\hat{S}_0\). We tune the two regularization weights (one per stage) at each measurement-noise level using a validation set of \(1024\) samples and clip the \(S_1'\) estimate to \([-1,1]\). We evaluate polarization error over the peak region of interest (ROI), defined as the wavelengths where the normalized ground-truth \(S_0\) exceeds \(10\%\) of its peak value, thereby restricting the metric to wavelengths with meaningful signal power. For each test sample, we compute the mean-squared error (MSE) over the ROI wavelengths and report the median and interquartile range of these per-sample ROI-MSE values across the test set. Although training minimizes the full-band MSE over the joint \([S_0,S_1']\) output, we report ROI-based error metrics for evaluation. We assess performance under a standard condition combining \(1\%\) measurement noise and \(1\%\) response noise.

\subsection{Robustness to Noise}
\begin{figure*}[!t]
    \centering
    \includegraphics[width=0.245\linewidth]{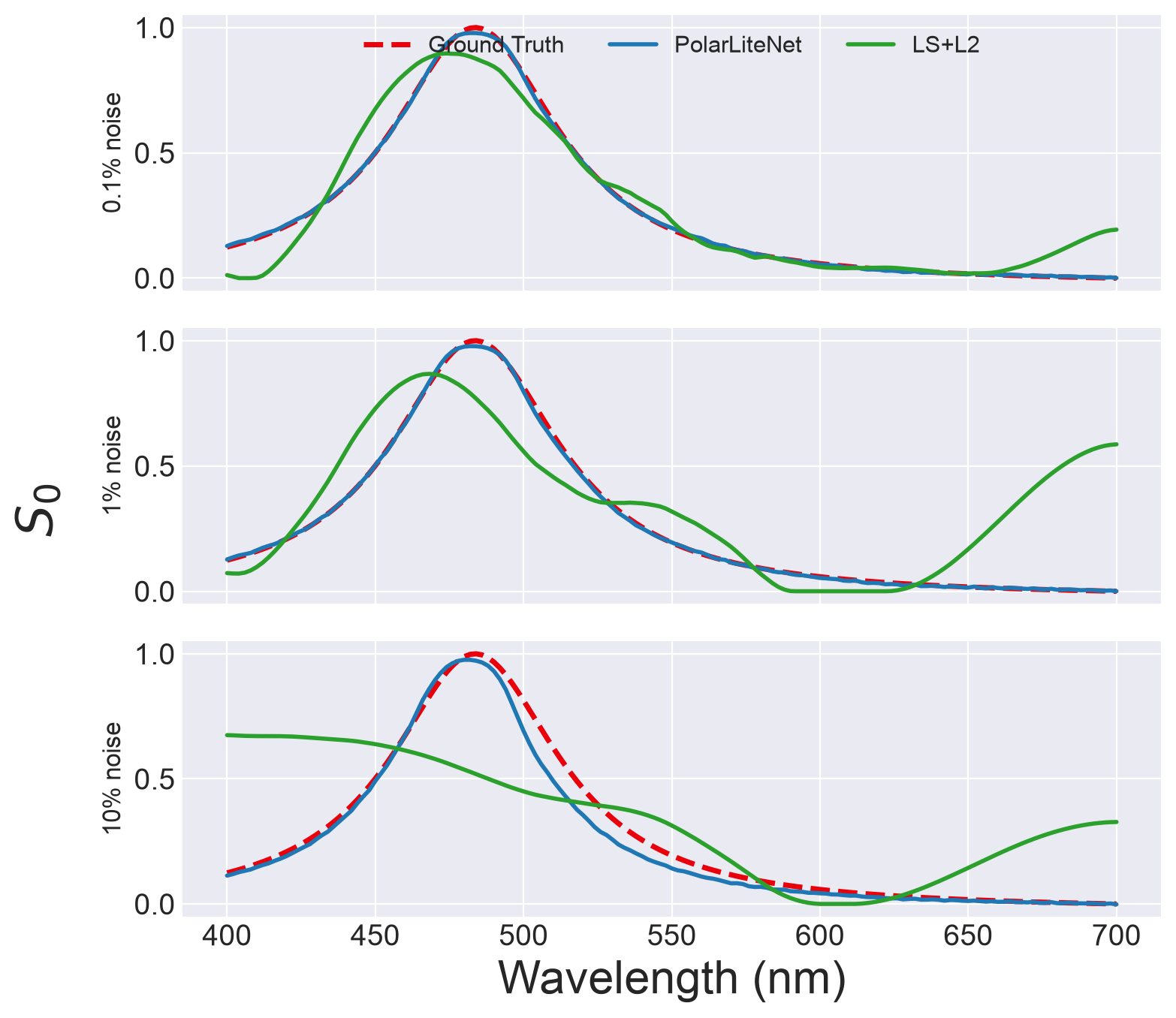}\hfill
    \includegraphics[width=0.245\linewidth]{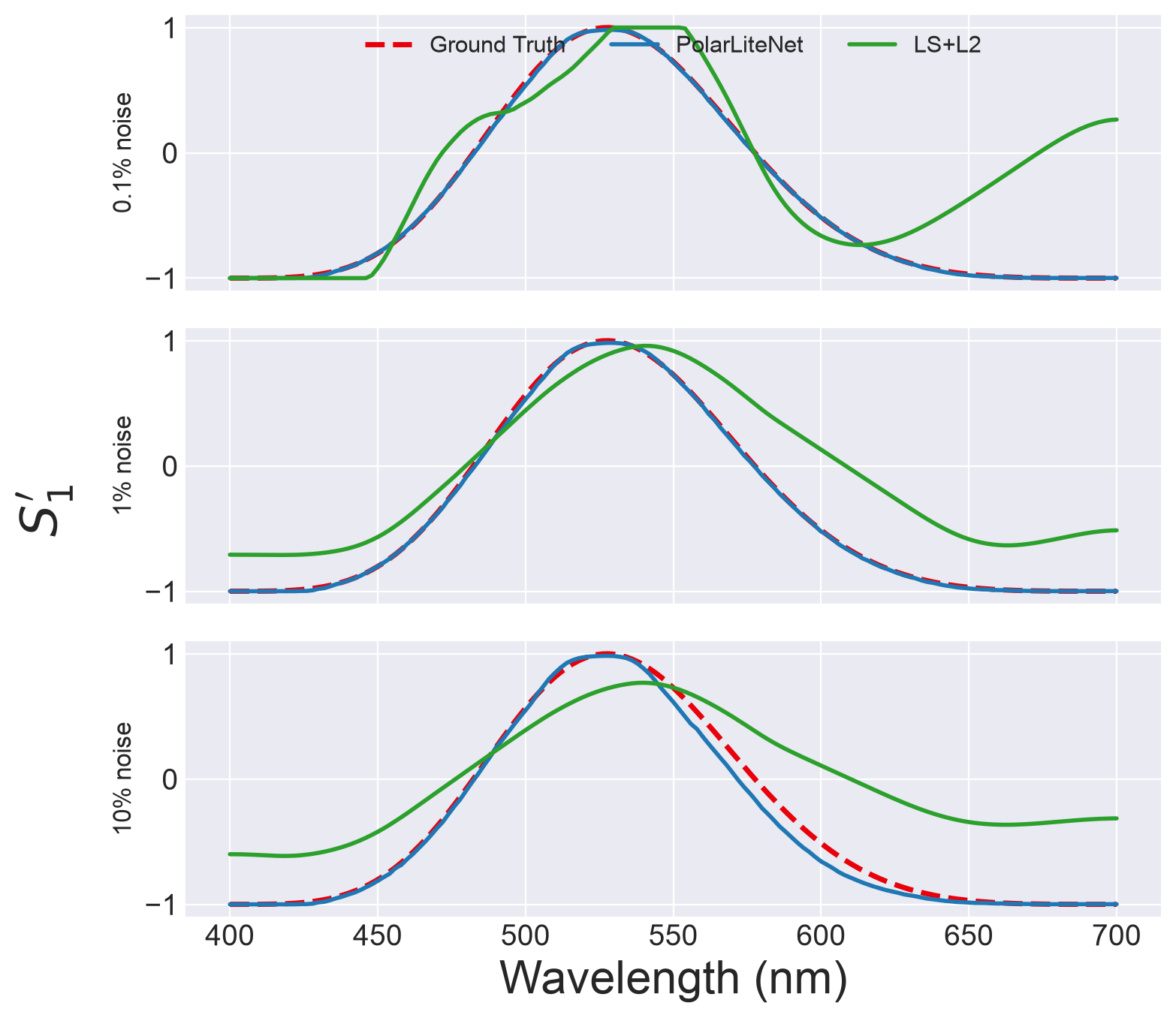}\hfill
    \includegraphics[width=0.245\linewidth]{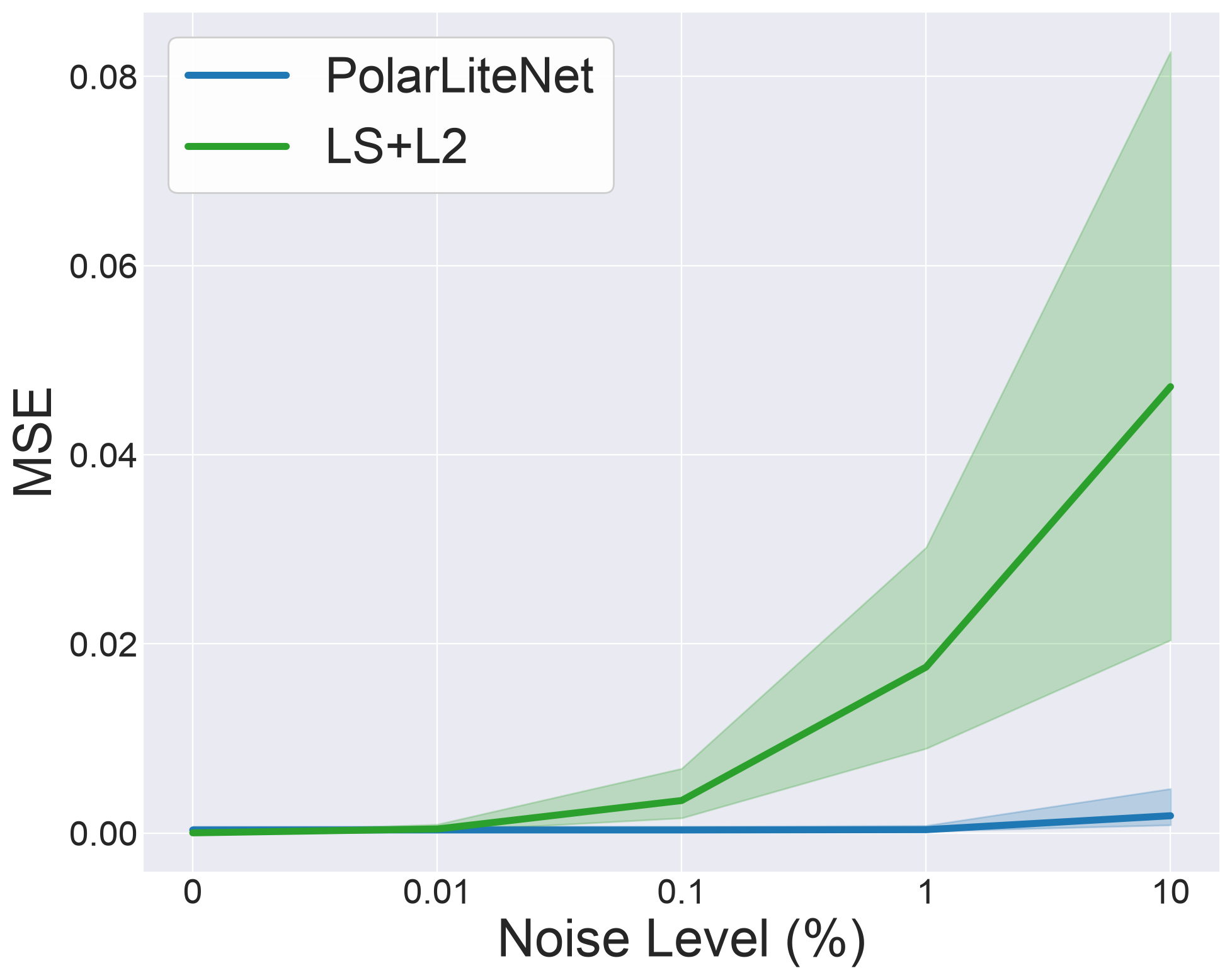}\hfill
    \includegraphics[width=0.245\linewidth]{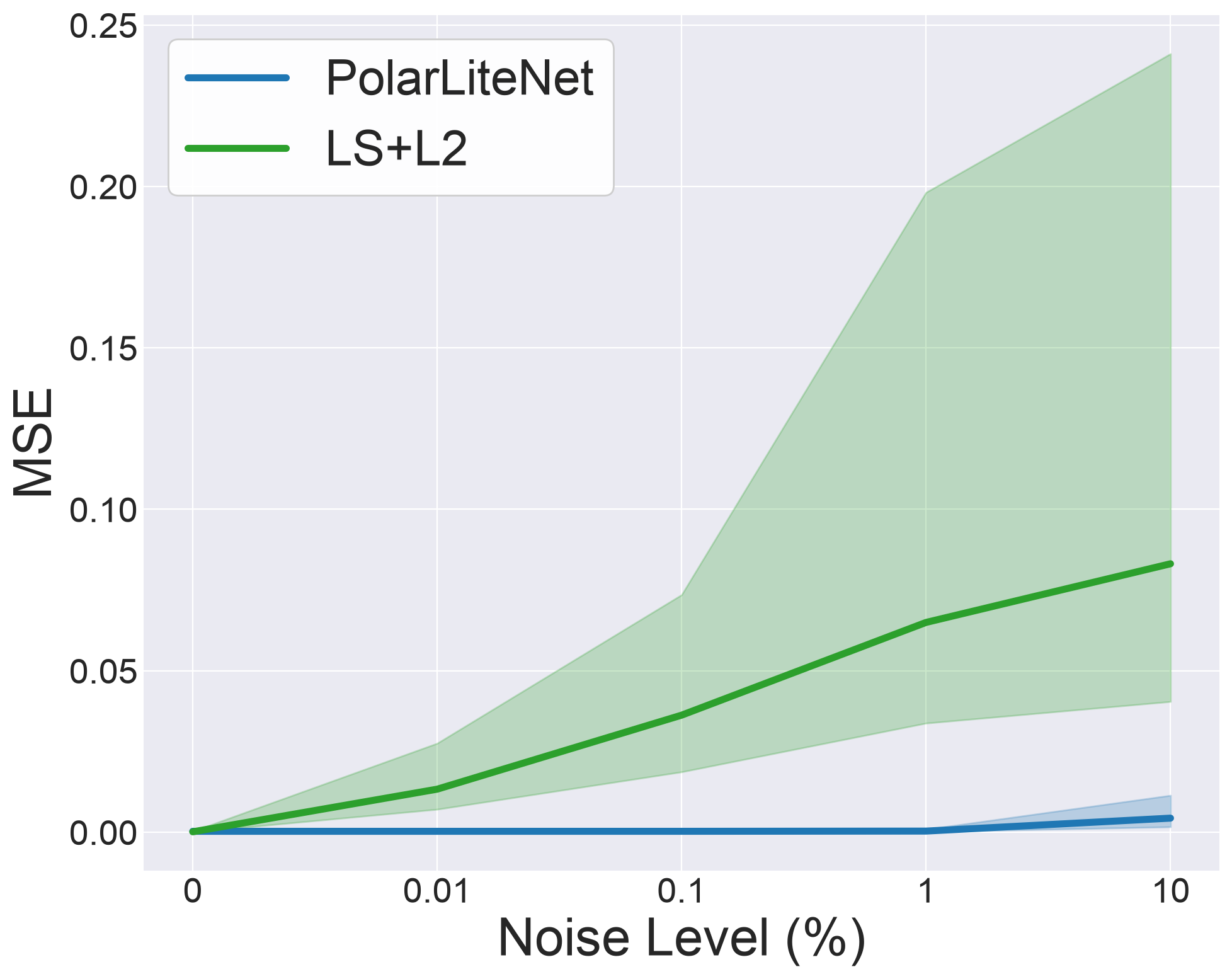}
    \caption{Performance versus measurement-noise level. \textbf{Left two panels:} example reconstructions of \(S_0\) and \(S_1'\) at three noise levels. \textbf{Right two panels:} ROI mean-squared error (MSE) versus noise scale; solid lines are the median and shaded bands the interquartile range. The ROI-MSE of PolarLiteNet (blue) remains low and stable, whereas that of LS+L2 (green) increases with noise.}
    \label{fig:reconstruction_and_mse}
\end{figure*}

\vspace{-0.15in}
Across the measurement-noise sweep (with response noise set to zero), PolarLiteNet reconstructions remain tightly clustered around the ground truth, whereas the spread of LS+L2 reconstructions increases rapidly (\Cref{fig:reconstruction_and_mse}, left two panels). Quantitative results (right two panels) show that the baseline is marginally more accurate only in the noise-free limit, as expected for an exact solver with perfectly consistent measurements, but it degrades sharply once noise is introduced. PolarLiteNet outperforms the baseline on \(S_1'\) at a noise level as low as \(0.01\%\), consistent with the analysis of \Cref{sec:methods}: because the polarization estimate is recovered from the weak difference signal \(I_x-I_y\), even minor first-stage \(\hat{S}_0\) errors are amplified in the second stage. PolarLiteNet avoids this two-stage process, and its learned prior stabilizes the estimate as the difference signal becomes noise-dominated. PolarLiteNet also outperforms the baseline on \(S_0\) from \(0.01\%\) onward. At realistic levels (\(1\%\) to \(10\%\)), PolarLiteNet's \(S_0\) error remains one to two orders of magnitude below LS+L2 with a narrow interquartile spread, whereas the LS+L2 \(S_0\) error continues to increase.

\begin{figure}[!t]
    \centering
    \includegraphics[width=\linewidth]{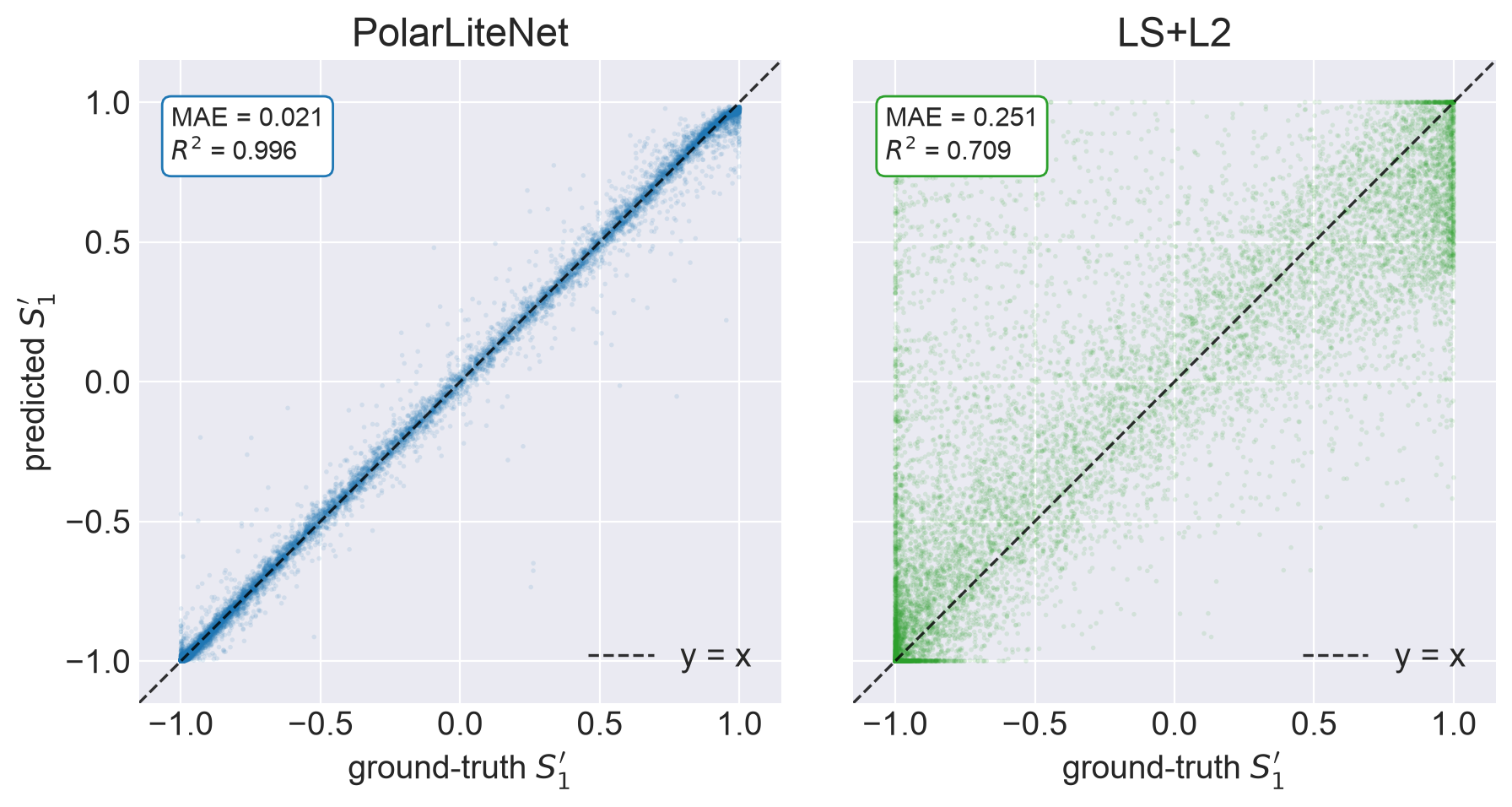}

    \vspace{0.15cm}

    \includegraphics[width=\linewidth]{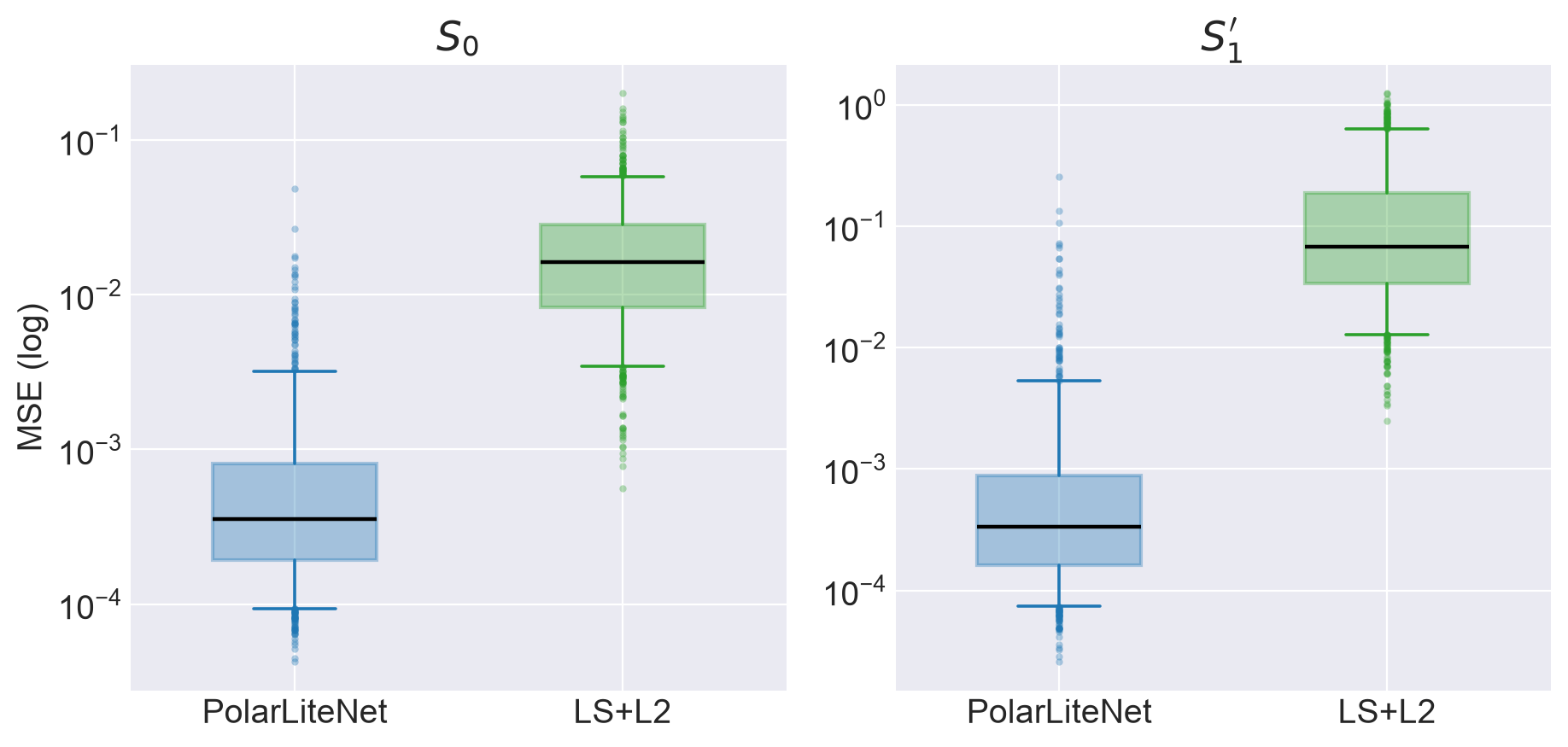}
    \caption{Reconstruction fidelity at the standard condition (\(1\%\) measurement and \(1\%\) response noise). \textbf{Top:} Comparison of predicted and reference \(S_1'\) values over the peak ROI. PolarLiteNet predictions cluster near the identity line, whereas LS+L2 predictions are widely scattered. \textbf{Bottom:} Per-sample ROI-MSE distributions for \(S_0\) and \(S_1'\). The ROI-MSE values for PolarLiteNet are orders of magnitude lower and have a smaller spread.}
    \label{fig:parity_error}
\end{figure}

\begin{figure}[!t]
    \centering
    \includegraphics[width=\linewidth]{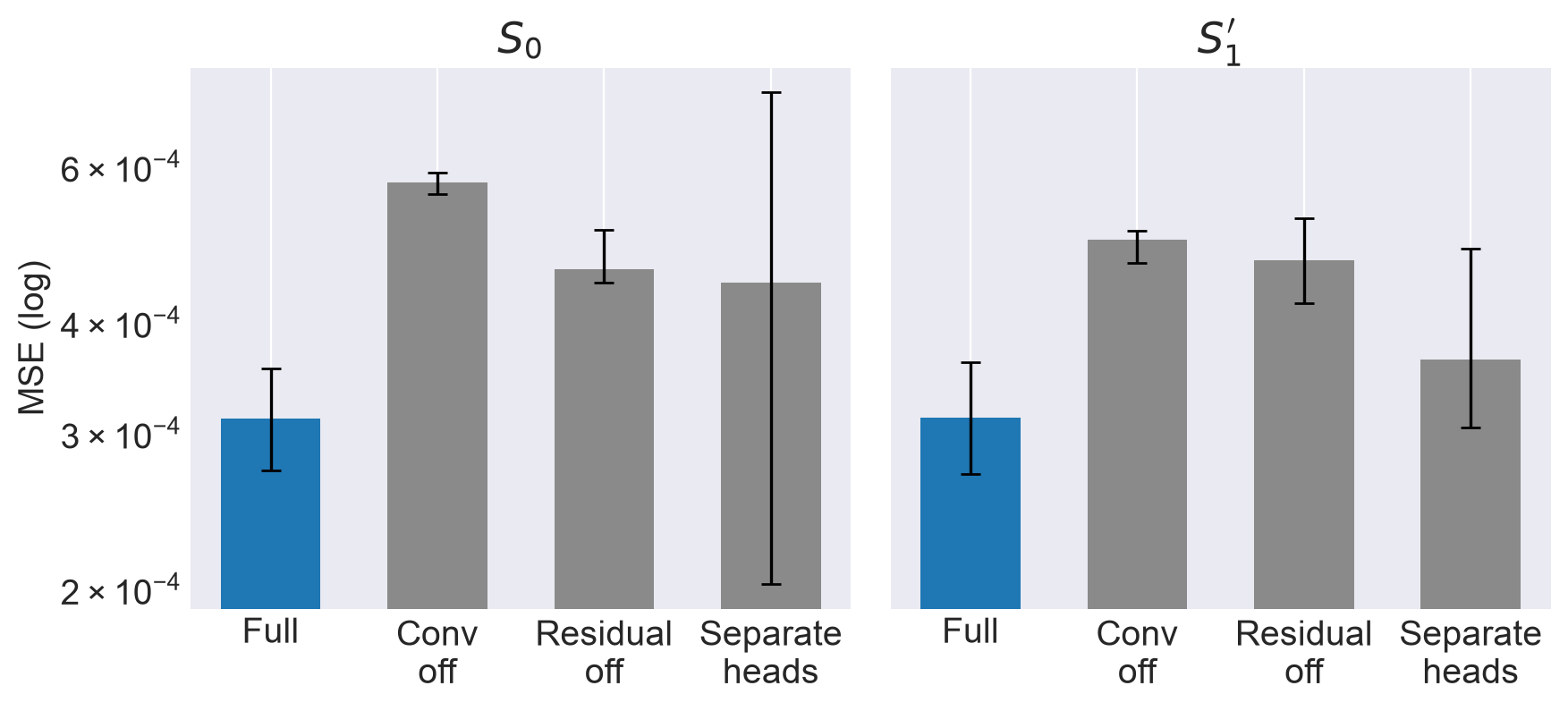}
    \vspace{0.15cm}
    \includegraphics[width=\linewidth]{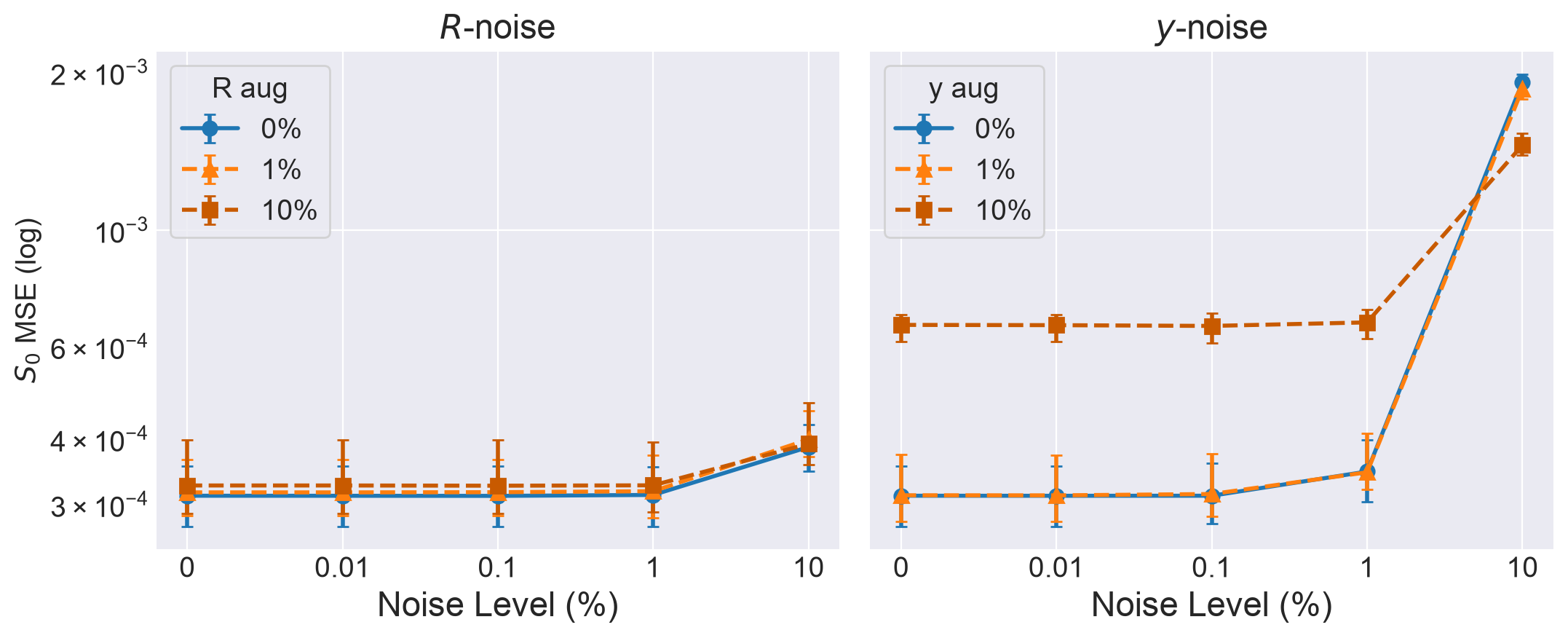}
    \caption{Ablation. \textbf{Top:} Clean-data ROI-MSE for the full model and variants without the convolutional block, residual connection, or joint head, averaged over five seeds. Error bars in all panels span the lowest and highest values among the five seeds. \textbf{Bottom:} \(S_0\) ROI-MSE versus the test-time noise level on the response \(R\) (\(R\)-noise, left) or the measurement \(y\) (\(y\)-noise, right). R aug and y aug in the legend give the training-time noise level on \(R\) and \(y\), respectively, with \(0\%\) denoting the noise-free full model. Within the evaluated sweep, response-noise augmentation does not outperform the noise-free model, whereas \(10\%\) measurement-noise augmentation trades clean-data accuracy for robustness at high noise levels.}
    \label{fig:ablation}
\end{figure}

\subsection{Reconstruction Fidelity at the Standard Condition}
At standard conditions, PolarLiteNet's \(S_1'\) predictions lie close to the identity line (\Cref{fig:parity_error}, top), with a mean absolute error (MAE) of \(0.021\) and \(R^2=0.996\), whereas the LS+L2 predictions are widely scattered, with an MAE of \(0.251\) and \(R^2=0.709\), as the first-stage error corrupts the polarization estimate. Per-sample error distributions confirm that PolarLiteNet exhibits lower errors and a narrower spread across the test set. Specifically, PolarLiteNet reduces the median ROI-MSE by approximately \(45\times\) on \(S_0\) (\(3.6\times10^{-4}\) vs.\ \(1.6\times10^{-2}\)) and by \(200\times\) on \(S_1'\) (\(3.3\times10^{-4}\) vs.\ \(6.7\times10^{-2}\)), with a substantially tighter error distribution.

\subsection{Computational Efficiency}
A single forward pass requires substantially less computation than the two-stage procedure. On identical CPU-only hardware, PolarLiteNet reconstructs a spectral--polarization pair in \(0.12 \pm 0.01\)~ms compared with \(9.9 \pm 2.5\)~ms for the SciPy LS+L2 implementation, representing approximately an \(80\times\) speedup. These timings correspond to processing a single spectrum on one thread of an Apple M3 CPU. The two LS+L2 stages employ \texttt{scipy.optimize.lsq\_linear} (trust-region reflective algorithm, tolerance \(10^{-10}\), maximum \(100\) iterations) and the SVD-based solver \texttt{numpy.linalg.lstsq} (singular-value cutoff \(4.1\times10^{-14}\)). This speedup surpasses the order-of-magnitude improvement reported for scalar reconstruction~\cite{chen_sim2real_2024}, as the baseline requires two sequential regularized solves. The consistent single-pass runtime and low variance support real-time, on-chip reconstruction.

\subsection{Ablation}
\label{sec:ablation}
\Cref{fig:ablation} isolates the contribution of each design choice. Regarding architectural components, removing the convolutional block or the residual connection increases the clean-data ROI-MSE beyond the spread across five training seeds, whereas splitting the joint output head into separate \(S_0\) and \(S_1'\) heads at a matched parameter count increases the mean error by less than that spread. The convolutional block yields the greatest benefit for \(S_0\). Because both the joint and separate-head variants decode in a single pass, this comparison measures the benefit of a shared representation rather than the benefit of mitigating sequential error propagation; we attribute noise robustness primarily to the learned prior (\Cref{sec:introduction}). Across the evaluated response-noise levels, training with response-noise augmentation does not outperform the noise-free model. In contrast, measurement-noise augmentation at \(10\%\) trades clean-data accuracy for robustness under high measurement noise. Given that training and test data share the same simulated response in this simulation-only setting, noise-free training remains the best-performing configuration among those evaluated. The impact of response augmentation on sim-to-real transfer, which falls outside this comparison, is discussed in \Cref{sec:discussion}.

\section{Discussion}
\label{sec:discussion}
We present PolarLiteNet, a lightweight neural decoder that jointly reconstructs the spectral power \(S_0\) and the normalized Stokes parameter \(S_1'\) from a polarization-sensitive GaN nanopillar encoder. PolarLiteNet brings device-informed neural inference to spectral–polarization reconstruction. It replaces the hand-crafted smoothness prior of the baseline with a prior learned from physically plausible spectra and replaces the two sequential solver stages with a single forward pass. On device-informed simulated data, PolarLiteNet surpasses LS+L2 under the evaluated noise conditions and reconstructs each spectral–polarization pair roughly \(80\times\) faster, highlighting its suitability for real-time, on-chip spectral–polarization sensing.

The principal limitation of this study is that both training and evaluation rely on the same device-informed generator derived from measured responsivity matrices, without reconstructing any experimental spectra. This constraint yields two consequences. First, the reported error metrics assess robustness to modeled noise rather than to the full range of nonidealities in a physical measurement chain; experimental validation on the encoder described by Kim \textit{et al.}~\cite{kim_spectral_polarization_2025} represents a logical next step. Second, this shared simulation setup limits the interpretation of the ablation in \Cref{sec:ablation}. Because training and testing use identical simulated responses, perturbing the response matrix during training introduces only nuisance variability, so observing no improvement in this setting is expected. Chen \textit{et al.} originally proposed response augmentation for a sim-to-real regime in which the deployed device responsivity deviates from the calibrated matrix~\cite{chen_sim2real_2024}. In that context, augmentation reduces the simulation-to-device gap; therefore, these results should not be interpreted as evidence against its application. A definitive assessment requires testing on measurements from a device distinct from the one used for calibration.

Several extensions follow directly. The joint-output formulation extends to the full Stokes vector: an encoder with additional pillar orientations or chiral elements provides the measurements required to recover \(S_2\) and \(S_3\), while the network requires only a wider output head. The generator produces single-peak Lorentzian spectra with a slowly varying polarization angle, representing the spectral profiles of the target applications. This training procedure extends to other spectral classes, including multi-peak and broadband spectra, by adapting the generator to the target application and revising the ROI evaluation accordingly. Finally, the \(0.12\)-ms CPU inference time and \(1.05\)-million-parameter model indicate that quantization and pruning warrant further evaluation before deployment on the sensor's readout electronics.

Taken together, these results indicate that for encoders with weak polarization contrast, the decoder, not the device, sets the practical limit on accuracy and speed. A lightweight, jointly trained neural decoder turns a noise-fragile, computationally intensive reconstruction into a fast, robust one suitable for real-time inference. Integrating the encoder and computing chip into a single package remains an objective for future work.

\begin{acknowledgments}
This research is supported by the National Science Foundation under awards 2317047 (for device design, fabrication, and measurements) and 2532643 (for machine-learning development).
\end{acknowledgments}

\section*{Author Declarations}

\subsection*{Conflict of Interest}
The authors have no conflicts to disclose.

\subsection*{Author Contributions}
\textbf{Wenxi Cai:} Conceptualization (equal); Methodology (lead); Software (lead); Investigation (lead); Validation (lead); Visualization (lead); Writing -- original draft (lead); Writing -- review \& editing (equal).
\textbf{Juhyeon Kim:} Resources (lead); Investigation (supporting); Data curation (lead); Writing -- review \& editing (supporting).
\textbf{Ruixing Jin:} Methodology (supporting); Software (supporting).
\textbf{Xiyuan Li:} Software (supporting).
\textbf{Qing Qu:} Conceptualization (equal); Methodology (supporting); Supervision (equal); Funding acquisition (equal); Project administration (equal); Writing -- review \& editing (equal).
\textbf{Pei-Cheng Ku:} Conceptualization (equal); Supervision (equal); Funding acquisition (equal); Project administration (equal); Writing -- review \& editing (equal).

\section*{Data Availability Statement}

The code and data supporting this study are available at \url{https://github.com/FishfishCai/PLN}.

\bibliography{references}

\par\medskip
\noindent{\footnotesize The following article has been submitted to APL Machine Learning. After it is published, it will be found at \url{https://pubs.aip.org/aip/aml}.}

\end{document}